# Controlling magnetization compensation in Co/Tb ferrimagnetic multilayers by Au buffer thickness

**Authors:** Lukáš Nowak[1], Martin Rejhon[1], Martin Veis[1], Jakub Zázvorka[1,*]

[1] Charles University, Faculty of Mathematics and Physics, Institute of Physics, Ke Karlovu 5, 121 16, Praha.

[*] corresponding author: jakub.zazvorka@matfyz.cuni.cz

**Abstract:**

Rare-earth/transition-metal ferrimagnets combine the low net moment, small stray field and fast dynamics of an antiferromagnet with the efficient readout of a ferromagnet, making them attractive for spintronics, magnetic recording, and emerging computing. Many of these functionalities are tied to the magnetization compensation temperature, $T_{Comp}$, which is conventionally tuned by changing the chemical composition, simultaneously altering the saturation magnetization and other magnetic parameters. Here we show that $T_{Comp}$ of ferrimagnetic Co/Tb multilayers can be engineered through the interface by varying the thickness of an Au buffer layer while the nominal Co and Tb thicknesses are kept fixed. Using atomic force microscopy together with temperature-dependent magnetometry on $Au(d)/Pt(5)/[Co(0.7)/Tb(t)]_{\times 6}/Au(5)$ stacks, we find that the buffer thickness controls the interfacial roughness and shifts $T_{Comp}$ over a wide range of temperatures. The compensation temperature tracks the non-monotonic evolution of the interfacial morphology. A single mild annealing reveals that the as-grown interfaces are metastable. We discuss possible mechanisms and suggest that roughness-induced intermixing at the Co/Tb interfaces is a possible origin of the shift. Buffer-layer roughness thus offers an interface route to tune the compensation temperature of ferrimagnetic multilayers, complementary to compositional control.

**Highlights**

- Au buffer thickness tunes the compensation temperature of Co/Tb multilayers
- The compensation temperature tracks the buffer-induced interfacial roughness
- Mild annealing at 390 K reveals a metastable as-grown interface state
- Interface engineering tunes $T_{Comp}$ without changing the nominal composition

# Figures

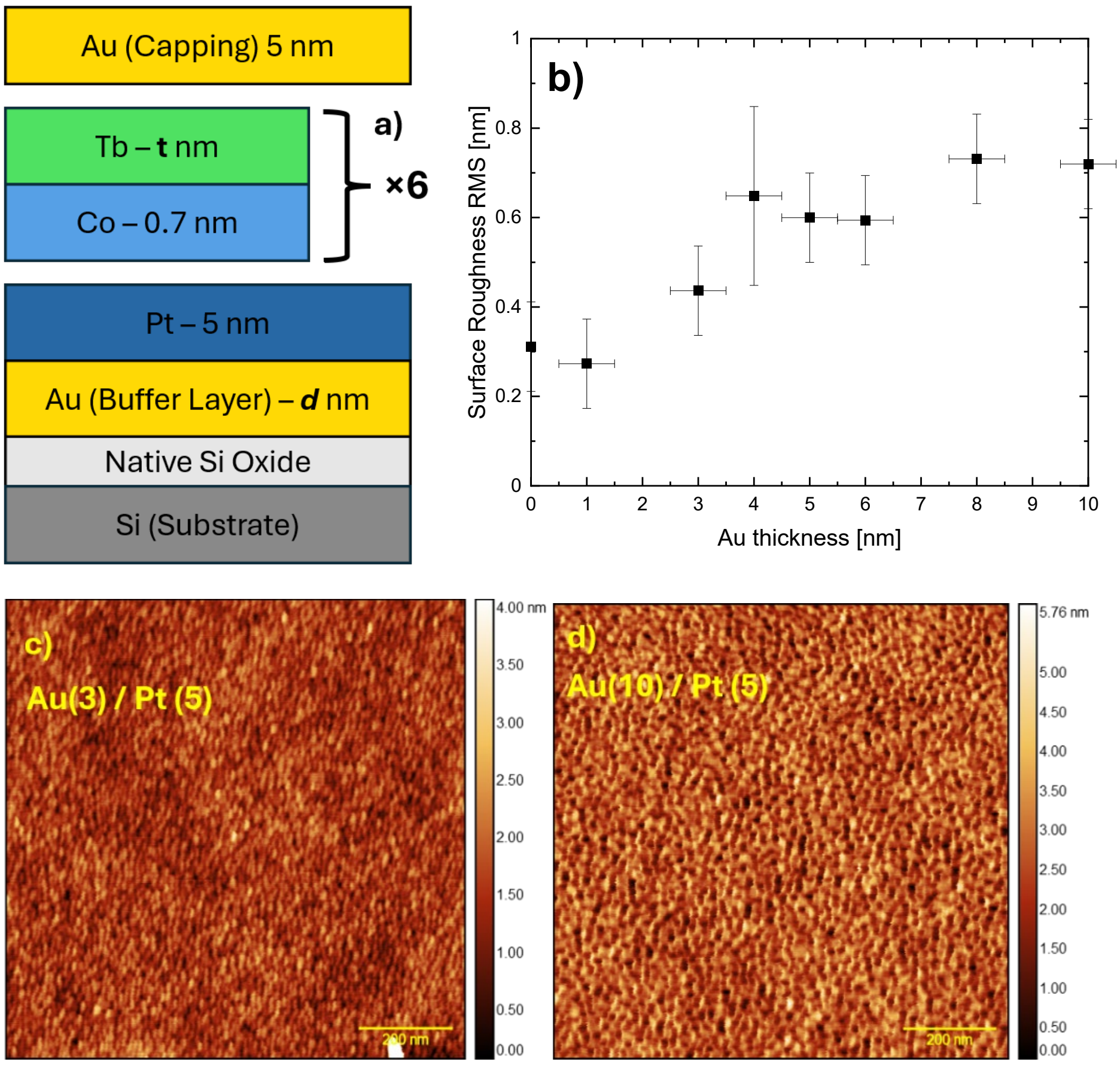

Fig. 1. a) Schematic of the studied multilayer system. b) Surface roughness of Au(d)/Pt(5) samples in dependence on the Au buffer layer thickness. c-d) AFM maps of Au(d)/Pt(5) complementary samples, revealing a columnar growth with higher buffer layer thicknesses.

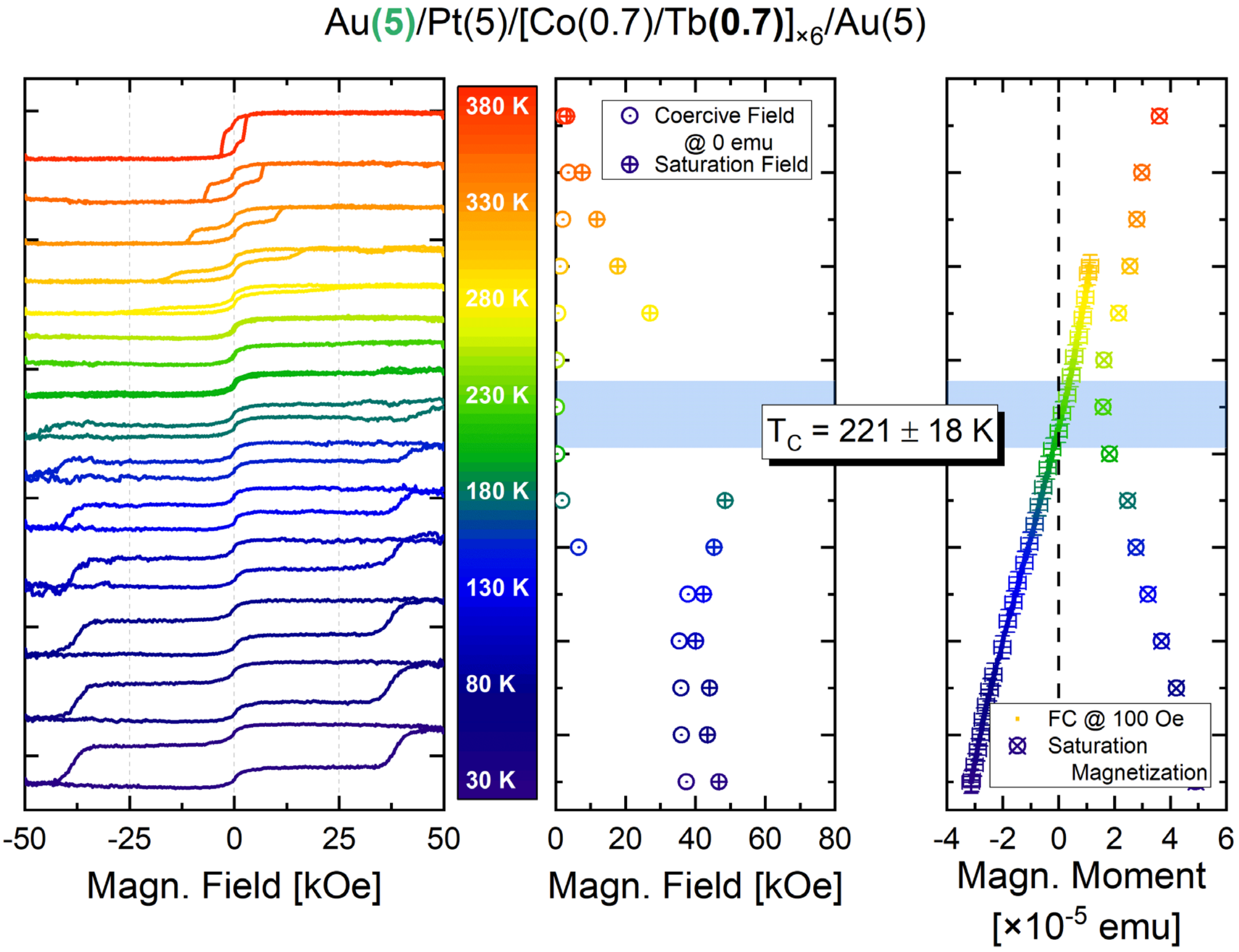

Fig. 2. Temperature-dependent magnetization measurement representative for all samples. Left: Temperature-dependent OOP hysteresis loops showing the changes in coercivity and anisotropy. Centre: Evaluated coercivity and width of individual parts of the hysteresis loops. Right: Temperature-dependent magnetization at 100 Oe magnetic field.

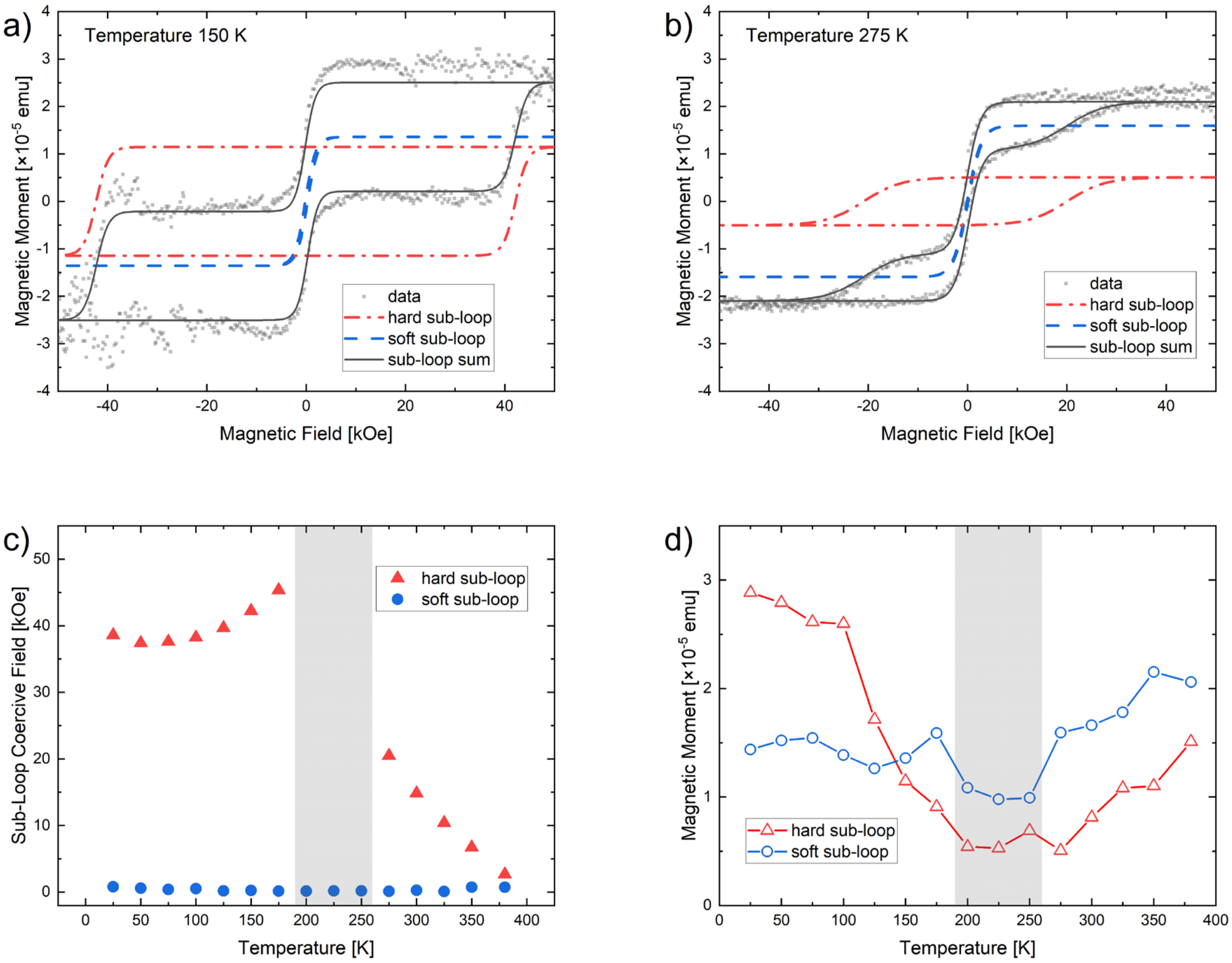

Fig. 3. Decomposition of the hysteresis loops of $Au(5)/Pt(5)/[Co(0.7)/Tb(0.7)]_{\times 6}/Au(5)$ into soft and hard sub-loops. a-b) Measured loops at 150 K and 275 K, below and above $T_{Comp}$, with the fitted soft (blue) and hard (red) sub-loops and their sum (black). c) Coercive fields of the sub-loops. d) Magnetic moments of the sub-loops. The grey band marks the region around $T_{Comp}$ where the hard sub-loop cannot be resolved reliably.

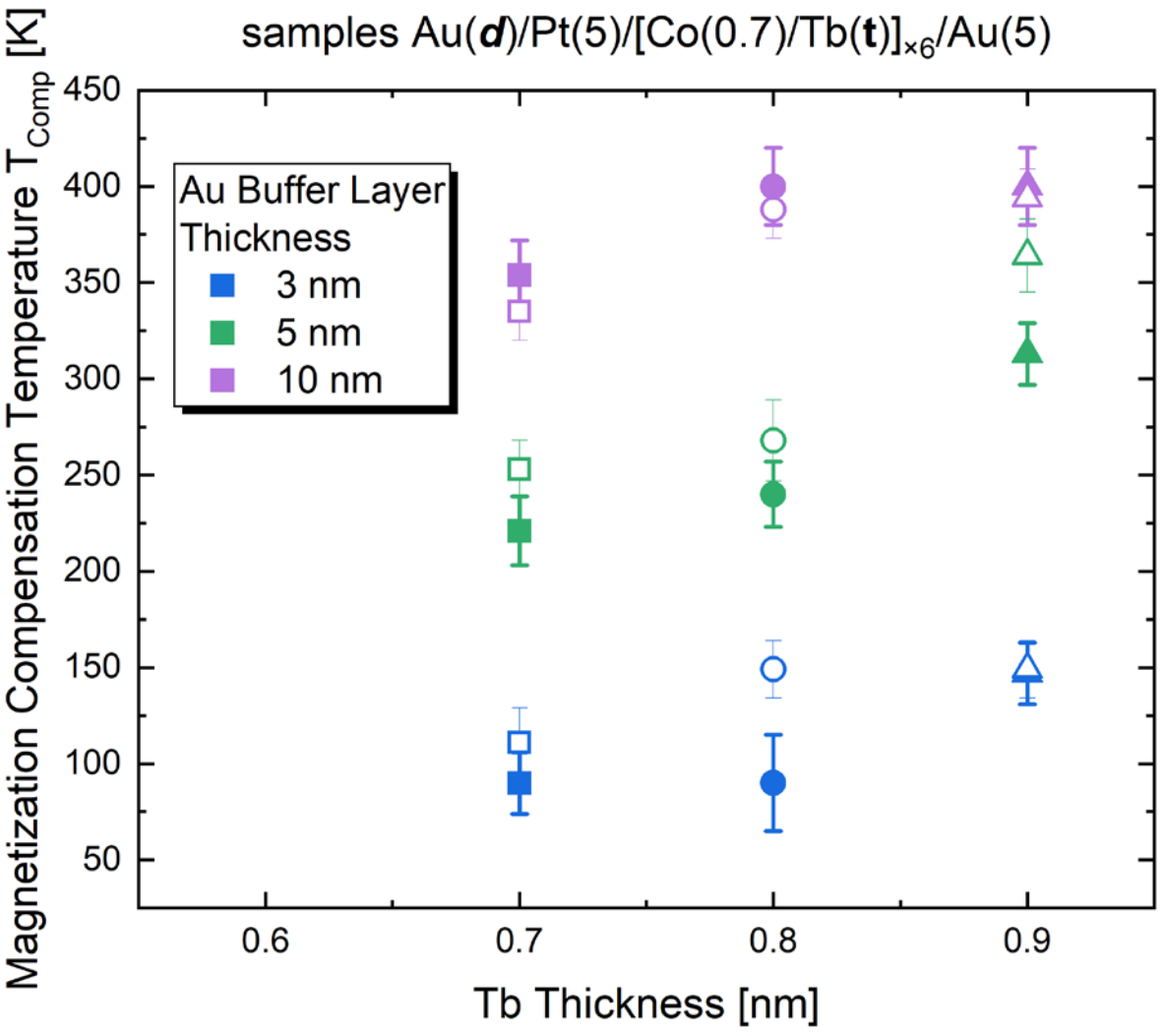

Fig. 4. Evaluated magnetization compensation temperature in dependence on the Tb layer thickness for Au buffer thicknesses of 3, 5 and 10 nm. Filled and open symbols denote the original and repeated sample series, respectively.

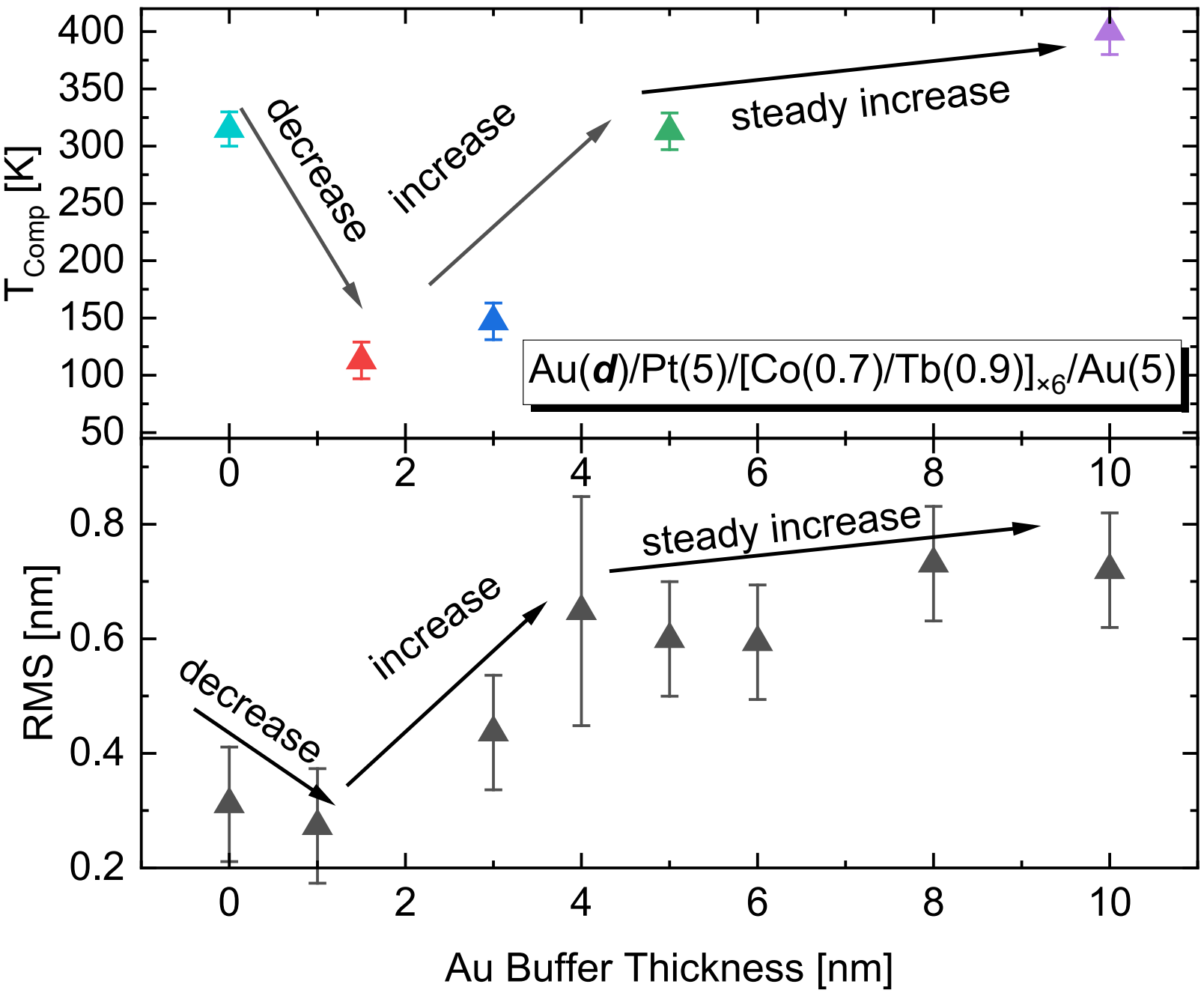

Fig. 5. Compensation temperature and RMS roughness of the interface in dependence on the Au buffer thickness for the Tb thickness of 0.9 nm.

# 1. Introduction

Ferrimagnets that combine a rare-earth and a transition-metal sublattice have become a substantial material class for spintronics, magnetic recording, and emerging computing concepts. Because two individual magnetic sublattices are coupled antiferromagnetically, these systems can approach a near-zero net magnetic moment with a correspondingly small stray field, while still being driven and read out as efficiently as a ferromagnet [1]. The same antiferromagnetic coupling supports fast magnetization dynamics, and all-optical switching of magnetization has been demonstrated in representative rare-earth/transition-metal systems such as GdFeCo and CoTb [2, 3]. These properties make ferrimagnetic thin films attractive for low-power and high-speed devices.

An important parameter of many ferrimagnets is the magnetization compensation temperature, $T_{Comp}$, at which the opposing sublattice magnetic moments compensate because of their different temperature dependences. Close to $T_{Comp}$ the net moment vanishes while the coercive field diverges [4]. Several phenomena of practical interest, including optically induced switching of magnetic domains and the stabilization of multidomain and labyrinth-like or skyrmion textures, are possible to emerge in this regime [1]. Controlled access to $T_{Comp}$ is therefore technologically valuable, both for setting the temperature at which a device operates and for reaching the antiferromagnetic-like state of interest.

Conventionally, magnetic compensation in metallic ferrimagnets is tuned through the rare-earth to transition-metal composition and through interfacial intermixing [5, 6]. It also depends on the overall film thickness [6, 7]. Post-deposition treatment, such as ion irradiation, can also shift the $T_{Comp}$ by modifying material interfaces [8, 9]. These approaches are effective, however, they usually change the nominal composition or the amount of magnetic material, which couples $T_{Comp}$ to the saturation magnetization and to other magnetic parameters which are usually aimed to be constant.

Multilayers offer an additional and largely independent degree of freedom, namely the interface [10]. In a Co/Tb multilayer ferrimagnet, the antiferromagnetic coupling and the effective sublattice balance are defined at the interfaces, so that the interfacial roughness and intermixing strongly influence the magnetic response [7, 11, 12]. Importantly, application-motivated phenomena, such as single-shot all-optical switching and related fast reversal have been reported in Co/Tb and synthetic-ferrimagnetic multilayers as well [13, 14]. A multilayer geometry therefore allows the interface to be engineered while preserving the nominal layer thicknesses (and therefore the volume of the magnetic material).

Recently, it was demonstrated that the thickness of an Au buffer layer can be used to control the interfacial roughness of ferromagnetic Pt/Co multilayers and, through it, the magnetic anisotropy and coercive field, while the saturation magnetization remains nearly unchanged [15]. Here, we show that varying only the Au buffer thickness in $Au(d)/Pt(5)/[Co(0.7)/Tb(t)]_{\times 6}/Au(5)$ multilayers (thicknesses in parentheses in nanometres) tunes the magnetization compensation temperature over a wide range, from roughly 90 to 400 K, at fixed nominal Co and Tb thicknesses. By correlating $T_{Comp}$ with the buffer-induced interface morphology and discussing the possible microscopic mechanisms, we establish buffer-layer roughness as a route to engineer the compensation temperature of ferrimagnetic multilayers through the interface rather than solely through composition.

## 2. Experimental Procedures

### 2.1. Samples

Two sets of samples were prepared by an ultrahigh-vacuum magnetron sputtering system with a base pressure below $10^{-8}$ mbar. The first set, Au(***d***)/Pt(5) was grown to characterize the surface morphology of the interface between platinum and magnetic layer as a function of the Au buffer layer thickness. The thickness ***d**, was chosen* 0, 1, 3, 4, 5, 6, 8 and 10 nm. The second set, $Au(\boldsymbol{d})/Pt(5)/[Co(0.7)/Tb(t)]_{\times 6}/Au(5)$, was used to study changes in magnetic properties and the magnetization compensation temperature. For the second set, the Au buffer thickness was ***d*** = 0, 1.5, 3, 5 and 10 nm and the Tb layer thickness was t = 0.7, 0.8 and 0.9 nm, while the Co layer thickness was kept constant at 0.7 nm to ensure samples with perpendicular magnetic anisotropy (PMA). The two sample series share the Au thicknesses of 0, 3, 5 and 10 nm, at which the roughness and the compensation temperature are compared directly. The denser morphology series only serves to map the full RMS(d) dependence. The samples were deposited on naturally oxidized (100) undoped silicon substrates, cleaned ex situ by acetone and ethyl-alcohol baths prior to deposition. Argon was used as the sputtering gas at a working pressure of $3.6 \cdot 10^{-3}$ mbar for Co deposition and $5 \cdot 10^{-3}$ mbar for all other elements. All samples were grown at room temperature, and the substrate holder was kept rotating at 20 RPM to ensure lateral homogeneity. Apart from the Au buffer thickness, the deposition parameters were identical across the whole set. Compared with our previous work on Pt/Co multilayers [15], the sputtering geometry was modified to achieve smoother interfaces. Without this adjustment, the interfacial roughness would exceed the nominal thickness of the individual magnetic layers. The top Au layer serves as a capping layer to prevent oxidation of the magnetic stack. Its growth is identical across all compositions and is therefore ruled out as the cause of the observed trends. The morphology samples were left uncapped to probe the virgin Pt surface defined by the Au buffer layer thickness.

### 2.2. Atomic Force Microscopy

The surface morphology was characterized by atomic force microscopy (AFM) using a Park Systems NX 10 AFM system with a silicon AFM probe (PPP-CONSTR; Nanosensors), operated in contact mode. The measurements were performed ex situ immediately after deposition to minimize contamination and oxidation and were used to extract the root-mean-square (RMS) roughness and representative surface profiles of the buffer.

### 2.3. Magnetometry

The magnetic properties were investigated using a Quantum Design Physical Properties Measurement System (PPMS) equipped with a vibrating-sample magnetometer (VSM). Each sample was first saturated by a full loop at 300 K. The temperature dependence was then obtained by field-cooling at 100 Oe from 300 K to 25 K. Magnetic hysteresis loops were subsequently recorded on warming up to 390 K in steps of 20 or 25 K, with the out-of-plane magnetic field sweeping over ±5 T, consistent with the perpendicular magnetic anisotropy of the stack. For each hysteresis, we evaluated the saturation magnetization, the coercive field (defined as the field at which the magnetization crosses zero), and the saturation field. The magnetization data were corrected for the substrate's diamagnetic background. As the present study concerns relative changes and trends, the magnetization was not normalized to the magnetic-layer volume and is given in the measured units of emu. Each loop was in addition decomposed into a soft and a hard sub-loop. After the loop sequence, the field-cooled magnetization at 100 Oe was measured once again from 390 K downward, referred to as the measurement after heating. The sample stayed at the highest temperature for the time duration of several minutes.

## 3. Results and Discussion

The studied multilayer stack is shown schematically in Fig. 1(a), together with the RMS roughness of the Au(d)/Pt(5) samples as a function of the Au buffer thickness (Fig. 1(b)) and representative AFM maps (Fig. 1(c, d)). These uncapped samples serve as a proxy for the interface on which the magnetic multilayer is grown. The Pt surface defines the roughness of the first Co/Tb interface and, through the conformal growth of the ultrathin layers, of the following ones. The Au buffer grows in the Volmer-Weber mode, as expected for sputtered metallic films [15-17]. At the lowest thicknesses, Au forms isolated islands, which coalesce with increasing thickness, after which the growth proceeds in a columnar manner. The smoothest Pt surface, with an RMS roughness of about 0.3 nm, is obtained for buffers of about 1 nm. For thicker buffers, the columns become higher, and the RMS roughness increases up to about 0.7 nm for 10 nm of Au. Over the whole series, the roughness thus remains of the order of, and mostly below, the 0.7 nm thickness of the individual Co and Tb layers.

Gold is used here only as a convenient means to vary the roughness of the Pt surface through its island growth. The buffer is buried under 5 nm of Pt and is not in contact with the magnetic layers. Its influence is transmitted only through the morphology of the subsequent interfaces. We therefore do not attribute the effects reported below to a specific property of Au, and other buffer materials with a thickness-dependent roughness could serve the same purpose, as shown for Cu buffers in Pt/Co multilayers [15].

Fig. 2 shows the temperature-dependent measurement of the sample $Au(5)/Pt(5)/[Co(0.7)/Tb(0.7)]_{\times 6}/Au(5)$, which was chosen as a representative of the whole series. The left panel shows the out-of-plane hysteresis loops recorded on warming after field cooling at 100 Oe, the central panel the evaluated coercive fields, and the right panel the magnetization measured during field cooling at 100 Oe together with the saturation magnetization. The field-cooled magnetization changes sign at about 220 K, where the saturation magnetization is minimal, and the coercive field diverges. This vanishing of the net magnetization marks the magnetization compensation temperature, $T_{Comp}$, at which the opposing Co and Tb sublattice moments cancel [4]. For this sample, we obtain $T_{Comp} = 221 \pm 18$ K. We note that the hysteresis loops retain a finite moment even close to $T_{Comp}$. A full loop always aligns the sample with the applied field, and the discrete temperature steps of the loops do not coincide exactly with $T_{Comp}$, whereas the field-cooled magnetization probes the net moment at low field. $T_{Comp}$ determined in this way changes with both the Tb thickness and the Au buffer thickness, as discussed below.

With increasing temperature, the loops change from sharp, almost square switching to a more gradual reversal, indicating the formation of a multidomain state. Such a state is favourable for labyrinth-like domain patterns or skyrmionic textures near compensation [1, 18]. Moreover, the loops show a two-step reversal over a broad temperature range.

Similar two-step loops were reported for CoFe/Tb multilayers, where they were decomposed into a reversal close to zero field, with a moment nearly independent of temperature, and a reversal of the antiferromagnetically coupled region, which carries the compensation [11]. In exchange-coupled ferrimagnetic bilayers, the two contributions are referred to as soft and hard [19]. Following this approach, we decompose each loop into a soft and a hard sub-loop, each described by a hyperbolic tangent with separate centers for the decreasing and increasing field branches. The decomposition reproduces the measured loops well, as shown in Fig. 3(a, b) for 150 K and 275 K, i.e., below and above $T_{Comp}$. The soft sub-loop has a coercive field below 1 kOe, whereas the coercive field of the hard sub-loop reaches several tens of kOe.

The temperature dependence of both sub-loops is shown in Fig. 3(c, d). On approaching $T_{Comp}$ from below, the coercive field of the hard sub-loop increases, so the loops can no longer be closed, and the hard coercive field is only a lower bound. Above $T_{Comp}$ it decreases again with increasing temperature. At the same time, the moment of the hard sub-loop decreases to a pronounced minimum. A diverging coercivity together with a vanishing net moment is the characteristic signature of magnetization compensation [4, 11, 20]. In a narrow window around $T_{Comp}$ the hard sub-loop cannot be resolved reliably, and these points are not used. The soft sub-loop maintains a coercive field below 1 kOe across all temperatures and changes considerably less with temperature than the hard one. For the sample in Fig. 3, it carries the smaller part of the moment far from compensation. The same behaviour of the hard sub-loop is found in all samples with $T_{Comp}$ within the measured range. Each sample therefore exhibits a single compensation temperature, identified from the hard sub-loop, which coincides with the minimum of the saturation moment and with the sign change of the field-cooled magnetization.

Fig. 4 summarizes $T_{Comp}$ for all Tb thicknesses and for Au buffers of 3 nm and thicker, where the dependence on the buffer is monotonic and therefore directly usable for tuning. The full data set including the thinner buffers is shown in Supplementary Fig. S2. At fixed nominal Co and Tb thicknesses, $T_{Comp}$ increases with Au thickness, and the buffer alone shifts $T_{Comp}$ over a range of about 90 K to above 380 K across the series (values above room temperature should be taken with caution, as discussed below). A thicker Tb layer shifts $T_{Comp}$ to higher temperatures, as expected from the larger Tb content [6, 7]. To verify that the effect is not an artifact of a single deposition, the whole series was grown again in an independent sputtering run (open symbols in Fig. 4). The compensation temperatures of both sets agree within the uncertainty, so the buffer-induced shift is reproducible.

Fig. 5 compares $T_{Comp}$ with the RMS roughness of the corresponding Au/Pt surfaces for the Tb thickness of 0.9 nm. Both quantities follow the same non-monotonic dependence on the Au thickness. They decrease from the sample without buffer, reach a minimum for the thinnest buffers, where the interface is smoothest, and increase again as columnar growth develops. In the island-growth regime for the thinnest buffers, the RMS value describes the interface only incompletely, since coverage and island size change markedly even as the RMS remains low. Thus, the correlation in the monotonic regime above 3 nm is the more robust one. As the nominal thicknesses of Co and Tb are identical in all samples, the change of $T_{Comp}$ is connected with the buffer-induced interface morphology rather than with the deposited composition, in line with the known sensitivity of magnetic properties to interface roughness [12, 21, 22].

The microscopic origin of the buffer-induced shift of $T_{Comp}$ cannot be determined from magnetometry alone. Several mechanisms known from rare-earth transition-metal multilayers can contribute.

One possibility is that the sublattice balance, and with it $T_{Comp}$, is controlled by a narrow region around each interface. In sputtered Tb/Co multilayers, Tb is magnetically ordered only within about 1.5 nm of each interface, owing to its antiferromagnetic coupling to Co, and $T_{Comp}$ depends on the layer thickness [23]. Part of a thicker Tb layer can therefore remain paramagnetic, thereby shifting the compensation of multilayers relative to alloys of the same average composition [20, 23]. In thin rare-earth transition-metal films, the compensation is moreover shifted by a magnetically dead rare-earth layer and by a reduced local atomic moment [6].

The interfacial regions may also be only weakly coupled to the rest of the stack and then reverse separately. In CoFe/Tb multilayers, the topmost CoFe sublayer next to a partially oxidized Tb layer switched close to zero field [11]. A very thin nonmagnetic spacer is sufficient for such a decoupling. In perpendicular [Co/Ni]N/TbCo stacks, a Ta interlayer of only 0.24 nm split the reversal of the ferromagnetic and ferrimagnetic parts into two separate steps, and the interlayer coupling vanished at about 0.6 nm [24]. Similarly, in stacks combining ferromagnetic Au/Co and ferrimagnetic Tb/Co or Tb/Fe multilayers, a thin Au layer inserted directly at the Tb interface weakened the interlayer coupling by about a factor of thirty and extended the range of a sequential, two-step reversal [20]. A magnetically dead interfacial layer of comparable thickness may act in the same way. In our stacks, the bottom Pt/Co and the top Tb/Au interfaces, as well as roughness-dependent coupling across the Co/Tb interfaces, may play similar roles and contribute to the soft sub-loop.

The interface morphology may also affect the composition of the stack. For individual layers of 1 nm and below, as in our samples, sputtered Tb/Co multilayers were reported to behave structurally as homogeneous alloys [23] and to show magnetic properties similar to those of alloy films [20]. In Tb/FeCo multilayers, no significant difference between the multilayer and the alloy was found below a critical layer thickness, which points to strong interfacial intermixing [25]. Electron microscopy of Tb/Co multilayers revealed well-defined interfaces, but with non-negligible interdiffusion and roughness [26]. Inhomogeneous diffusion of this kind can produce regions with different Tb-to-Co ratios. In CoFe/Tb multilayers, laser heating changed a square loop into a two-step loop, which was ascribed to alloys of different atomic concentration formed by interfacial diffusion [11], and ion irradiation was used to create regions with different sublattice dominance in Tb/Co multilayers [9] or to reduce the amount of magnetically active Tb through intermixing and oxidation [27]. If the stack consists of regions of different composition, each with its own local compensation, these regions add up to a two-step reversal and to an effective $T_{Comp}$ that depends on the interface morphology.

A closely related effect is the variation of the layer thickness itself. On a rough surface, the individual layers are not uniformly thick, and since $T_{Comp}$ depends on the Tb thickness [7, 23, 26], local thickness fluctuations translate into a distribution of local compensation temperatures. Anisotropy may also be distributed across the sample. Interface roughness modifies the perpendicular anisotropy, the coercivity, and the domain structure [8, 12, 21, 22], and a tilted anisotropy axis was found in Tb/Co multilayers [26]. Such a distribution of anisotropy and coercivity can likewise split the reversal into sub-loops. In our series, the out-of-plane anisotropy also changes with the buffer thickness (Supplementary Fig. S8).

These mechanisms are not mutually exclusive, and all of them are expected to change with the buffer-induced morphology. Distinguishing between them requires a microscopic, element- and depth-resolved insight into the as-grown interfaces.

Additional information is provided by the thermal stability of the as-grown state. In our measurement sequence, the hysteresis loops are recorded during warming to 390 K, after which the field-cooled magnetization is measured again (see Experimental Procedures). The compensation temperature obtained from this second measurement differs from that of the first measurement for all samples (Supplementary Fig. S3). For samples with $T_{Comp}$ below room temperature, in which the first measurement captures the as-grown state, $T_{Comp}$ decreases systematically by approx. 60 K (Supplementary Fig. S3). As the heating is mild and the amount of deposited material remains unchanged, this change suggests a rearrangement at the interfaces, presumably interdiffusion of Co and Tb. Annealing-induced interdiffusion and degradation of the interfaces are well documented for Tb/Co and Tb/FeCo multilayers, although at higher temperatures [5, 14, 25]. The as-grown stacks are therefore in a metastable state, most likely a partially intermixed multilayer, rather than in an equilibrium homogeneous alloy or a stable mixture of separate phases. Therefore, for samples with $T_{Comp}$ above room temperature, which is reached only during the warming sequence, the extracted $T_{Comp}$ may already be affected by this rearrangement and should be considered with caution.

The same sensitivity is why we did not attempt a cross-sectional analysis using transmission electron microscopy. The preparation of a lamella by focused ion beam milling exposes the sample to local heating and to Ga ions, which are known to intermix Tb/Co multilayers and to promote Tb oxidation [27]. It would thus modify exactly the metastable state that is to be characterized.

In view of this metastability, we lean towards the interpretation that the buffer-induced roughness changes the degree of intermixing at the Co/Tb interfaces. A rougher Pt surface promotes a less continuous growth of the ultrathin layers and thus a stronger local mixing of Co and Tb, while the total amount of both elements is conserved. Atomistic spin simulations with a symmetric composition profile across the interface (Supplementary Figs. S4 to S7 and Table S1) show that such mixing raises the compensation temperature, in agreement with earlier simulations of [Tb/Co] multilayers [28], and thus reproduce the direction of the trend observed above 3 nm. Mixing is also a plausible source of the two-step reversal, as shown above for laser-heated CoFe/Tb multilayers [11].

We note, however, that heating to 390 K lowers $T_{Comp}$, so a thermally driven mixing does not simply continue the buffer-induced trend. Thermal interdiffusion is not restricted to the immediate interfaces, may be asymmetric and drives the stack toward a more alloy-like state, which the simulations of symmetric interfacial mixing do not describe. We therefore present interfacial mixing as a possible explanation, motivated mainly by the observed thermal instability of the as-grown state, and not as an established mechanism.

Owing to the metastable nature of the as-grown interfaces, the microscopic mechanism cannot be identified unambiguously from the present data. Experimentally, however, we show that in as-grown Co/Tb multilayers the thickness of a buffer layer, through the roughness it imparts to the interfaces, controls the compensation temperature over a wide range at fixed nominal composition. As the effect is reproducible and monotonic for buffers of 3 nm and thicker, buffer-layer roughness offers a practical way to set the compensation temperature of ferrimagnetic multilayers without changing the amount of the deposited magnetic material.

## Acknowledgement

This research was funded by the Czech Science Foundation (project No. 23-06691S) and the Charles University grant SVV–2026–260836.

## Competing interests

The authors declare no competing interests.

## Author Contributions

JZ and MV proposed the study and devised the methodology. LN and JZ prepared the samples studied. MR, LN, and JZ measured the AFM data. LN and JZ conducted magnetometry experiments and evaluated data. JZ conducted the theoretical simulations. JZ prepared the manuscript, and all authors commented on the manuscript.

## Generative AI disclosure

During the preparation of this work, the authors used Claude (Anthropic) to assist with language editing and readability, and with organizing and cross-checking the bibliography. All scientific content, including experimental data, atomistic simulations, data analysis, and conclusions, was produced by the authors. The authors reviewed and edited all AI-assisted output, confirmed the accuracy, and take full responsibility for the content of the publication.

# Controlling magnetization compensation in Co/Tb ferrimagnetic multilayers by Au buffer thickness

## Supplementary Information

**Authors:** Lukáš Nowak[1], Martin Rejhon[1], Martin Veis[1], Jakub Zázvorka[1,*]

[1] Charles University, Faculty of Mathematics and Physics, Institute of Physics, Ke Karlovu 5, 121 16, Praha.

[*] corresponding author: jakub.zazvorka@matfyz.cuni.cz

### *Temperature dependence and extraction of $T_{Comp}$*

Figure S1 a) and b) shows the full temperature-dependent data set for two representative compositions, illustrating in detail how the compensation temperature is determined. The left panel displays the stack of hysteresis loops recorded from 30 K to 390 K. The central panel shows the evaluated field parameters (coercive field at zero moment, sub-hysteresis coercive field, and saturation field) as a function of temperature, and the right panel shows the corresponding saturation magnetization. As the temperature approaches the magnetization compensation temperature, the net moment of the Co and Tb sublattices is minimized while the coercive field diverges, since an increasingly large field is required to reverse a vanishing net magnetization. The compensation temperature is therefore identified from the position of this divergence. The reported uncertainty reflects the finite-temperature step, the sharpness of the divergence, and the precision of background subtraction. Because $T_{Comp}$ is determined from several independently evaluated parameters, we quote the largest of these estimates as a conservative bound. It is therefore broader than the uncertainties typically reported for a single criterion. Comparing the two compositions confirms that the same evaluation procedure applies across the series and that the qualitative behaviour, double switching, diverging sub-loop widths, and a well-defined coercivity divergence are preserved.

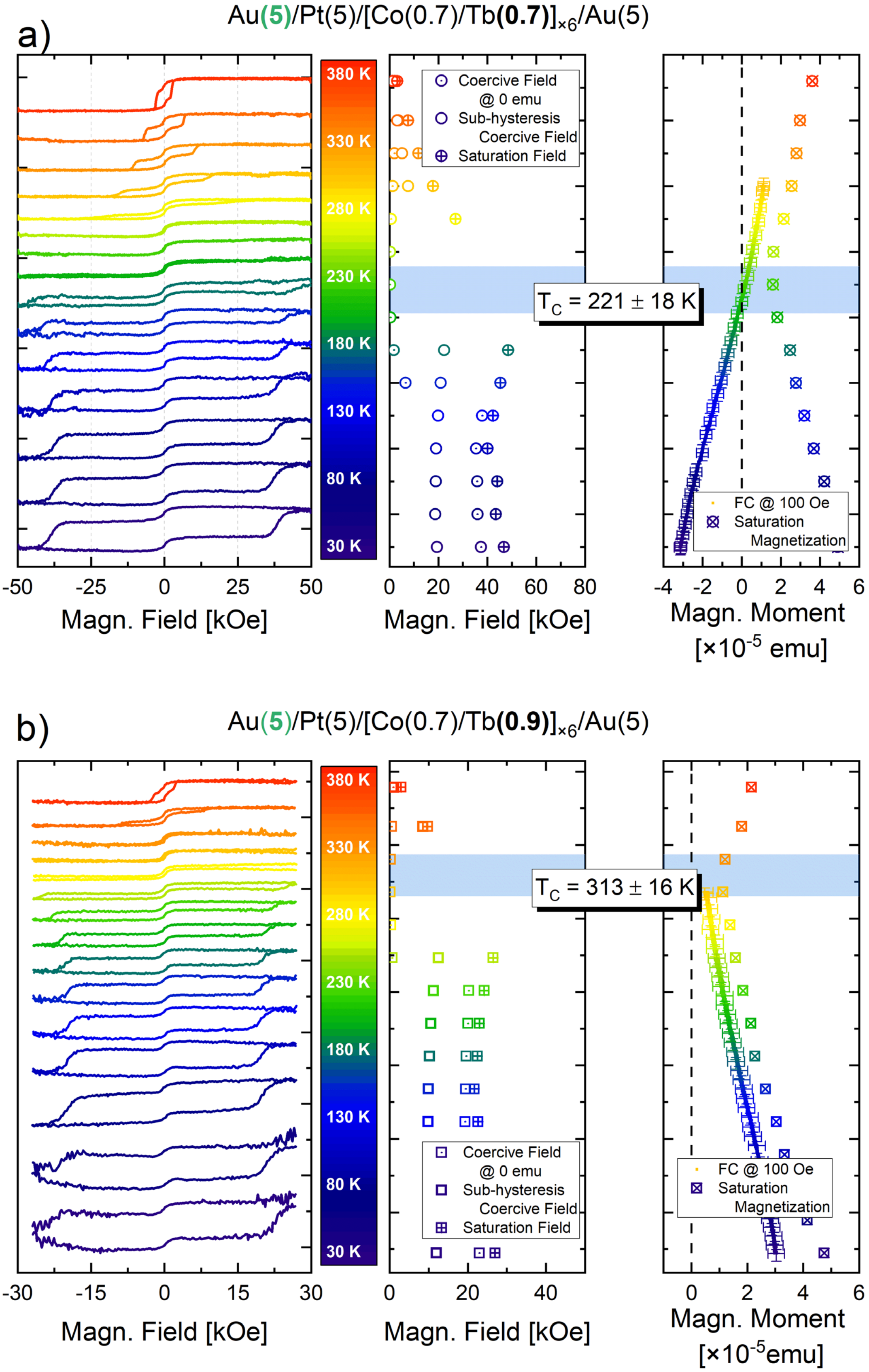

Fig. S1 a-b). Comparison of the temperature-dependent measurement for two different multilayer compositions.

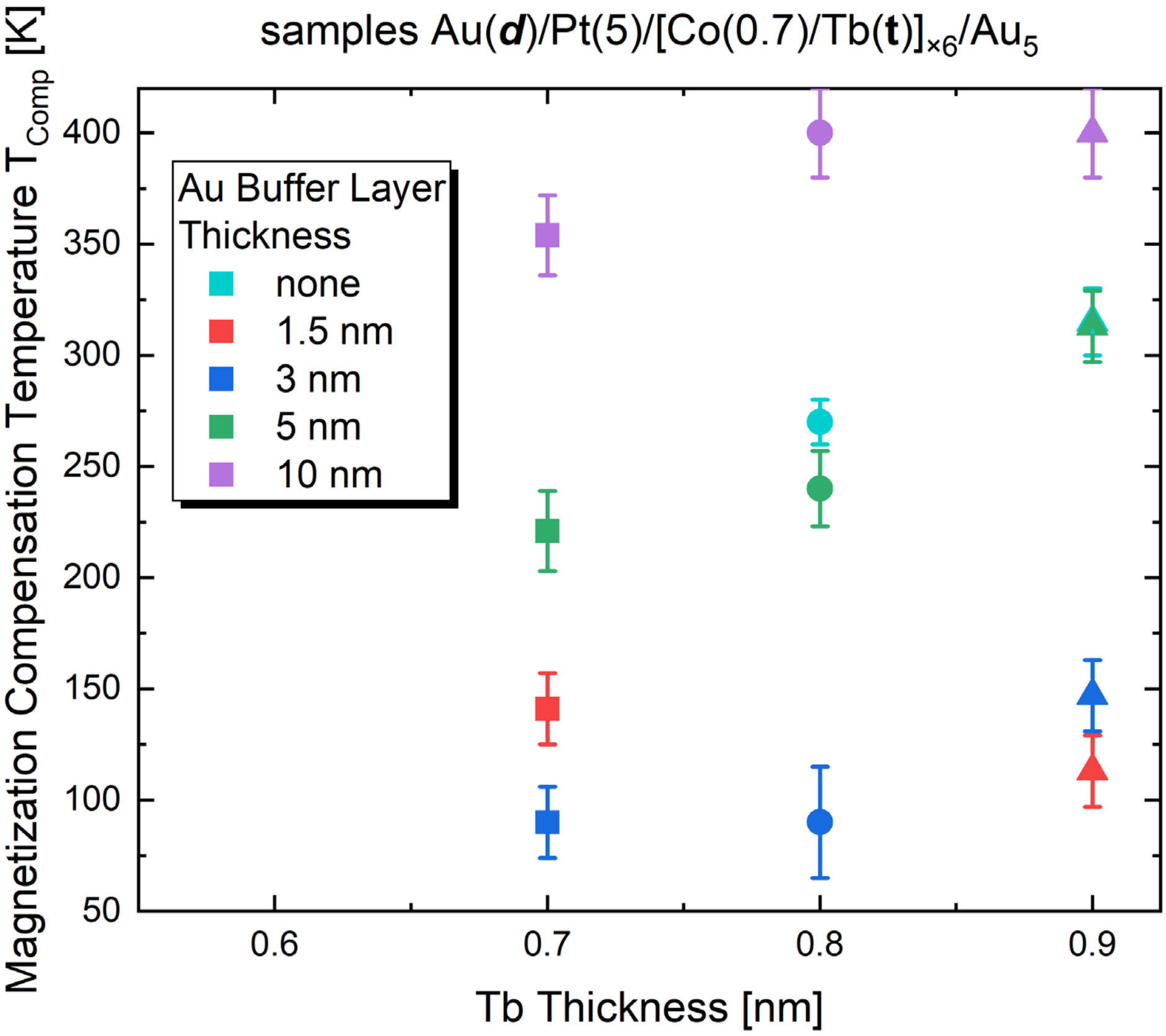

Fig. S2. Compensation temperature with dependence on the Au buffer layer thickness in the full studied range.

### ***Au-thickness dependence***

Figure S2 presents the compensation temperature as a function of the Tb layer thickness for the complete set of Au buffer thicknesses (no buffer layer, 1.5, 3, 5, and 10 nm), i.e., including the thinnest buffers that are omitted from the main-text figure for visual clarity. The data reveal the non-monotonic character of the effect. Starting from the sample without an Au buffer, $T_{Comp}$ first decreases with increasing Au thickness, reaches its lowest value and then increases again for the 5 and 10 nm buffers. This minimum coincides with the smoothest interface identified in the AFM measurements, confirming that the compensation temperature tracks the non-monotonic evolution of the interfacial roughness, and hence of the Au buffer thickness, rather than any change in nominal composition. The trend is reproduced for all three Tb thicknesses (0.7, 0.8 and 0.9 nm), the latter only shifting the absolute values of $T_{Comp}$, as expected from the change in the relative Tb content.

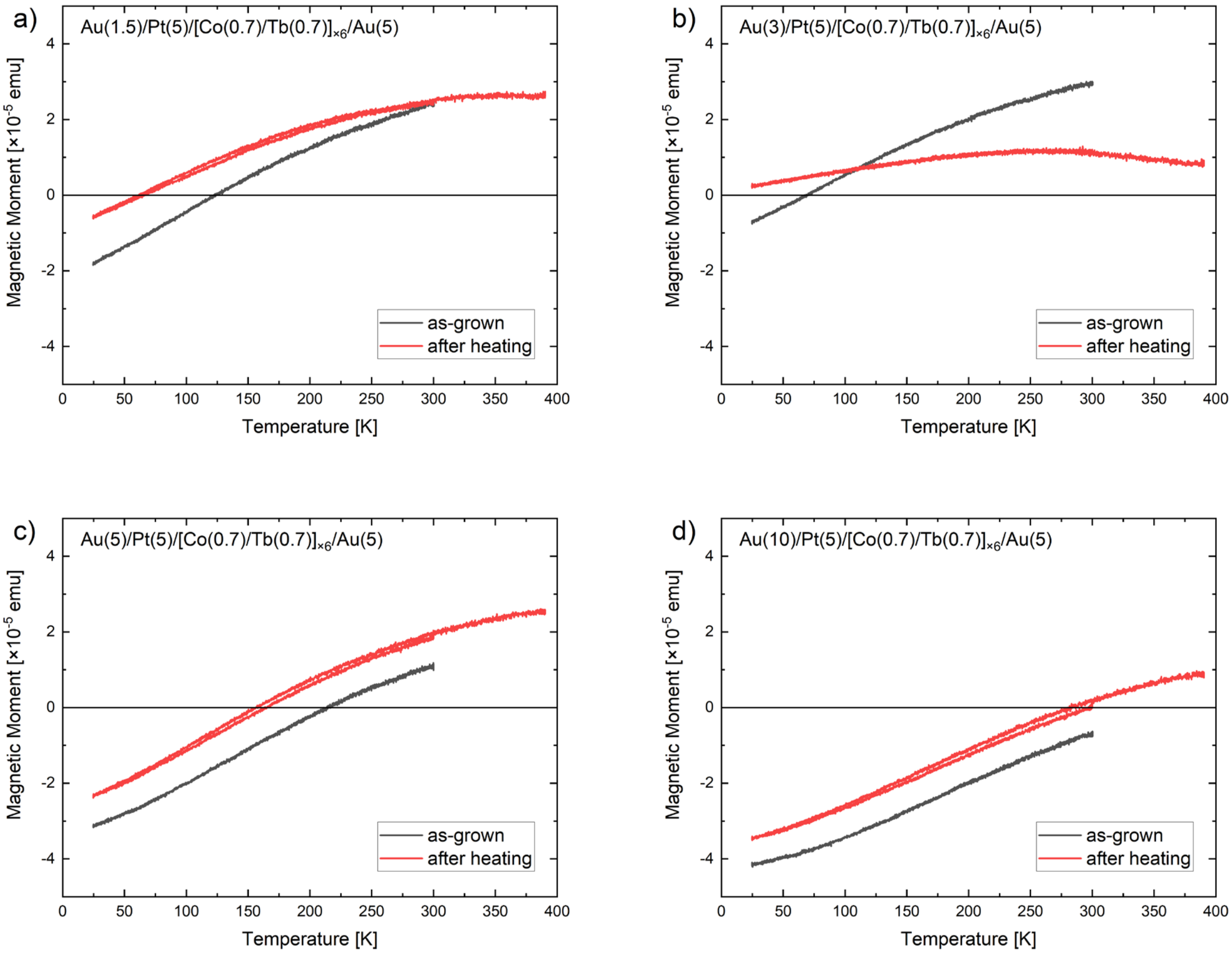

Fig. S3. Field-cooled magnetization at 100 Oe of the as-grown samples and after heating to 390 K for Au(d)/Pt(5)/[Co(0.7)/Tb(0.7)]$_{\times 6}$/Au(5) with d = 1.5 (a), 3 (b), 5 (c) and 10 nm (d).

### *Measurement after heating to 390 K*

The measurement sequence of each sample consists of a full loop at 300 K for saturation, field cooling at 100 Oe to 25 K while recording M(T), hysteresis loops measured on warming up to 390 K, and a second field-cooled M(T) from 390 K downward, labeled “after heating”. Fig. S3 compares the first and second M(T) for samples with 0.7 nm Tb and all four Au buffer thicknesses, which are representative of the entire series. The field-cooled magnetization changes sign at $T_{Comp}$, and the position of this sign change differs between the two measurements in all samples. For the buffers of 1.5 and 5 nm (Fig. S3a, c), $T_{Comp}$ decreases after heating by about 60 and 55 K, respectively. For the 3 nm buffer (Fig. S3b), no sign change is observed after heating, so that $T_{Comp}$ moves below 25 K. For the 10 nm buffer (Fig. S3d), $T_{Comp}$ of the as-grown sample lies above room temperature and is not reached by the first M(T). After heating, the sign change appears at about 290 K. A decrease in $T_{Comp}$ after heating is also found for the samples with 0.8 and 0.9 nm Tb. The consistent shift across samples of different Au and Tb thickness shows that the change is not an artifact of a single measurement and that the as-grown interfaces are metastable, being modified already by a mild thermal budget. A detailed study of the dependence on the annealing temperature is beyond the scope of this work.

### *Atomistic simulations: model and parametrization*

Due to the results obtained upon sample heating, we incline to explain the as-grown compensation temperature dependence on the buffer layer thickness with material intermixing at the interface. To model the effect of interfacial intermixing, the multilayer was represented in the Vampire atomistic simulation framework, using the Monte Carlo algorithm on a classical Heisenberg Hamiltonian, by a single Co/Tb repetition discretized into ten atomic layers, five nominally Co-rich and five nominally Tb-rich, with a lateral size of 50×50 atoms. The full set of simulation parameters is summarized in Table S1: a simple-cubic lattice with an atomic distance of 0.3 nm, atomic magnetic moments of 1.7 $\mu_B$ for Co and 8.0 $\mu_B$ for Tb, intra-sublattice exchange constants of $5 \times 10^{-21}$ J (Co) and $8 \times 10^{-22}$ J (Tb), an antiferromagnetic inter-sublattice exchange of $-1.4 \times 10^{-21}$ J, and a Gilbert damping of 0.1 (used only in dynamic runs, not in the Monte Carlo sampling). These values were chosen in accordance with previously published parameters for Co/Tb-type ferrimagnets [1-4]. The antiferromagnetic sign of the inter-sublattice exchange reproduces the ferrimagnetic compensation behaviour. Because the choice of crystal structure affects only absolute temperatures, not relative trends, the computationally simplest structure, simple cubic, was used [5].

The intermixing was introduced at the layer-resolved level, directly in the unit-cell input (UCF) files. Rather than assuming a particular diffusion model, unjustified given the small number of layers, we imposed pseudo-linear composition profiles, as illustrated schematically in Fig. S4(a). The relative Co:Tb occupation of each layer varies progressively across the interface (e.g., from a Co-rich 90:10 to a Tb-rich 10:90). A three-dimensional rendering of the resulting mixed system is shown in Fig. S4(b, c), with the Co and Tb species color-coded and the roughened interfacial region clearly visible. Two constraints were applied throughout: the total amounts of Co and Tb are conserved (so that the effect reflects redistribution rather than a change in nominal composition), and the mixing is symmetric about the central interface. The intermixing is then described by two independent parameters: the immediate interface mixing (IIM), which sets the degree of intermixing directly at the first adjacent Co/Tb layers, and the depth of mixing (DM), which sets how many adjacent layers participate in the gradient.

### *Simulated magnetization and parameter dependence*

Figure S5 shows selected simulated temperature dependences of the net magnetic length for increasing combined mixing (IIM/DM ranging from 0.1/0.1, a sharp interface, to 0.7/0.7, strong mixing). Each curve exhibits a pronounced minimum, which marks the simulated compensation temperature, as well as a high temperature drop corresponding to the Curie temperature. Increasing the mixing shifts the compensation minimum to higher temperatures (from ≈110 K for the sharp interface to ≈175 K for strong mixing) while the Curie point shifts accordingly, in agreement with the trends reported in the literature for intermixed ferrimagnets [6-9]. This consistency supports the validity of our parametrization, even though the absolute compensation temperatures are not expected to match the experimental values, since the classical Heisenberg description neglects quantum effects [2, 10].

Figure S6 shows the effect of the two mixing parameters by plotting the relative cobalt content of each layer across the stack. In the left panel, the immediate interface mixing at the central interface is held constant while the depth of mixing is varied, so that the composition gradient extends progressively deeper into the Co-rich and Tb-rich regions. In the right panel, the depth of mixing is held constant while the immediate-interface mixing is varied, thereby changing the abruptness of the composition step at the interface. The two profiles illustrate that IIM and DM act in a partially entangled manner: both increase the overall degree of intermixing and raise the simulated compensation temperature, which is why these simulations alone cannot unambiguously attribute the experimental shift to either parameter. A more detailed determination of the actual composition profiles and of the governing diffusion mechanism would be required to separate the two contributions.

Figure S7 presents a two-dimensional map of the simulated $T_{Comp}$ across the investigated mixing parameters, spanning from a sharp, unmixed interface to a nearly fully mixed state. Increasing both the immediate interface mixing and the depth of mixing raises the compensation temperature. Close to the fully mixed limit no compensation temperature can be identified, as the magnetization minimum vanishes; this regime approaches that of a homogeneous alloy, which these simple simulations are not designed to reproduce. The simulations show that a change of the composition profile at conserved overall composition shifts $T_{Comp}$ in the direction observed for the rougher interfaces, but they do not assign a particular mixing profile to a particular buffer thickness, nor do they reproduce the two-step reversal.

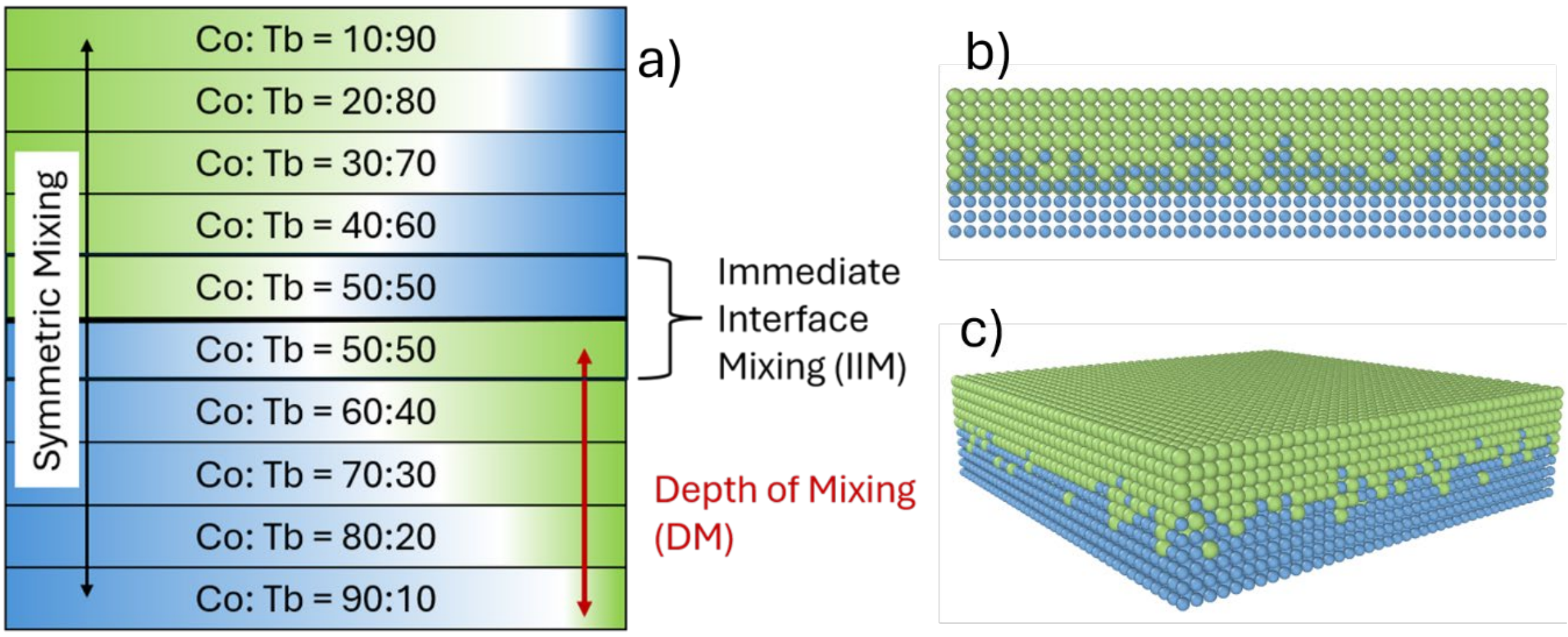

Fig. S4. a) Schematic of the atomic-scale material mixing. b, c) Top and side view visual representation of the simulated system.

| Parameters | Co | Tb |
|---|---|---|
| Lateral Atoms | 50×50 | |
| Atomic Layers | 5 | 5 |
| Atomic Distance | 0.3 nm | 0.3 nm |
| Crystalline Structure | SC | SC |
| Magnetic moment μ | 1.7 | 8.0 |
| Exchange $J_{ii}$ | $5×10^{-21}$ J | $8×10^{-22}$ J |
| Exchange $J_{ij}$ | $-1.4×10^{-21}$ J | |
| Damping α | 0.1 | |

Table S1. Parameters used for Vampire simulations of magnetization and compensation.

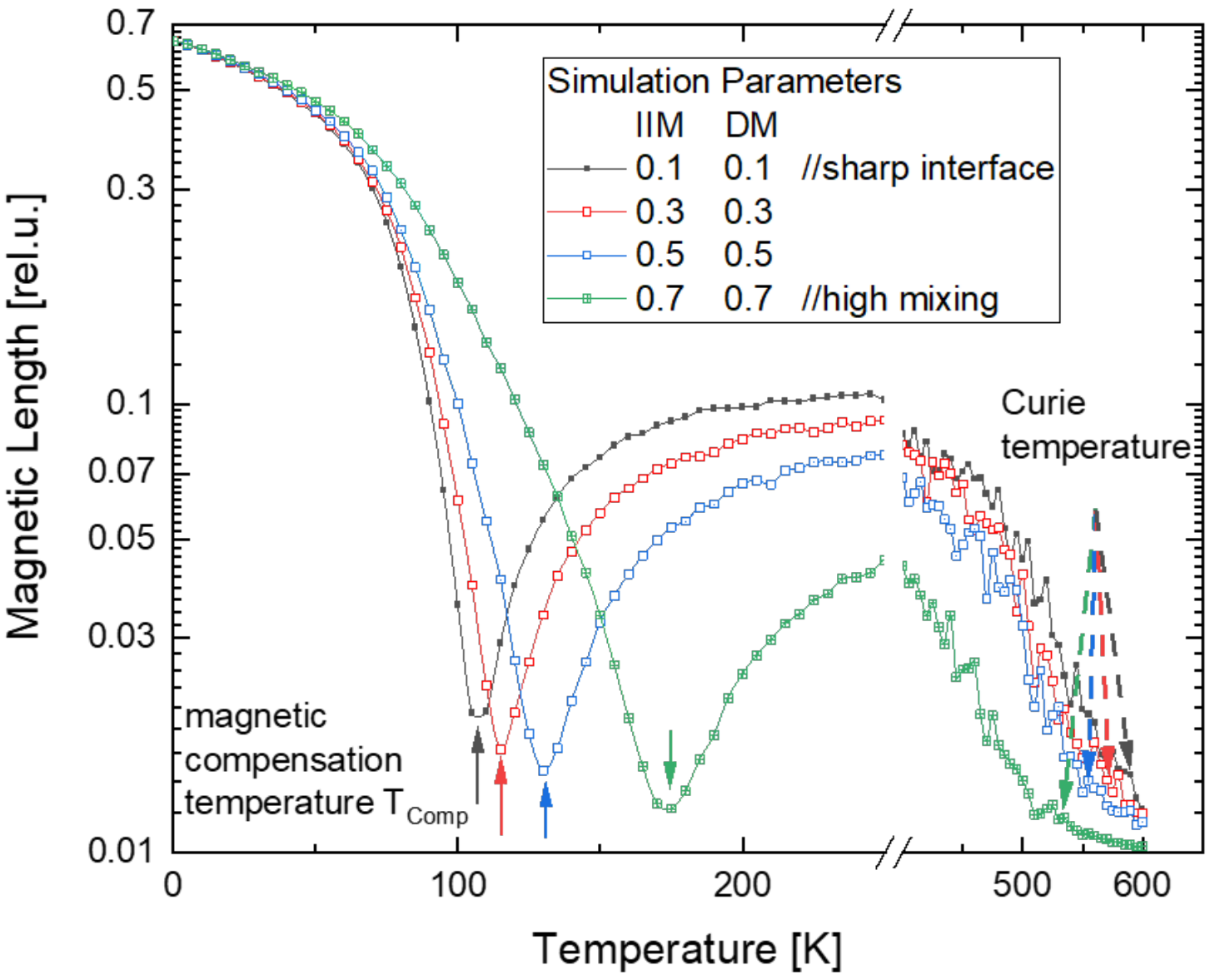

Fig. S5. Selected simulated temperature-dependent magnetizations with different mixing parameters.

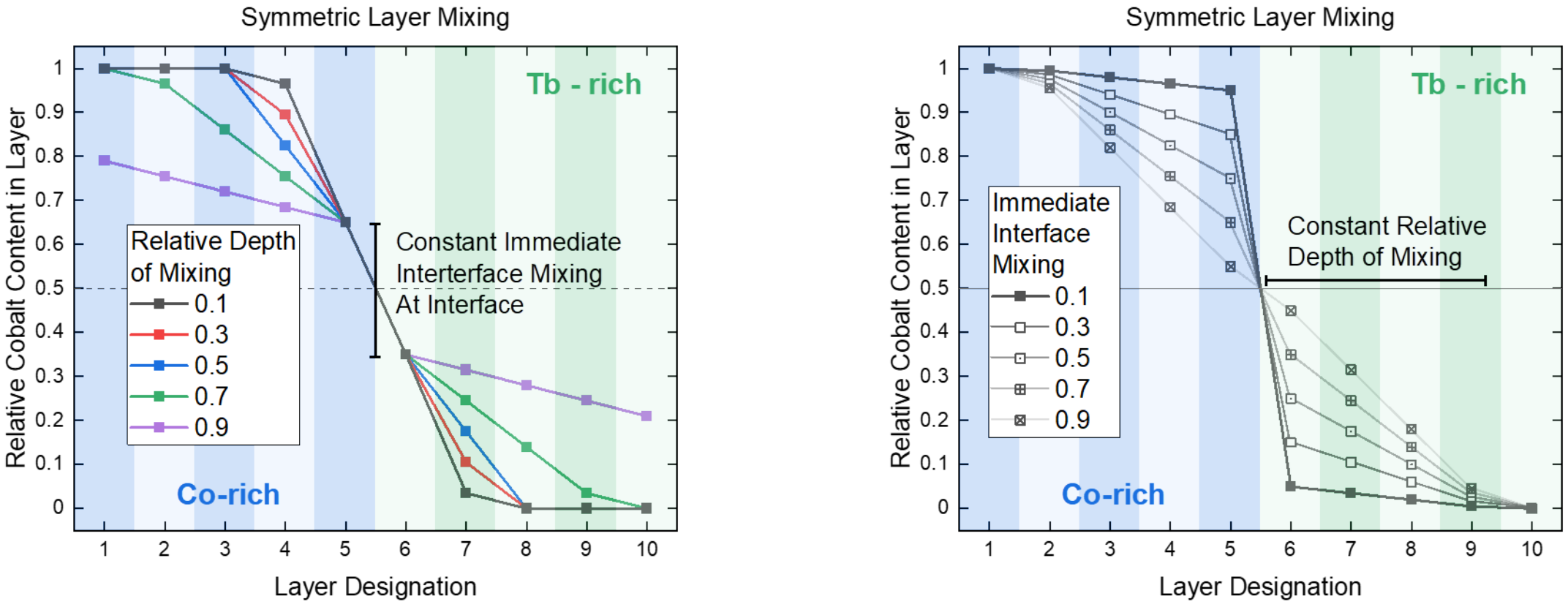

Fig. S6. Profiles of the individual layer compositions in dependence on the mixing parameters. Left: Constant mixing at the immediate Co/Tb interface, while the depth (number of layers involved in mixing) of mixing increases. Right: Constant depth of mixing while changing the mixing ratio at the immediate interface.

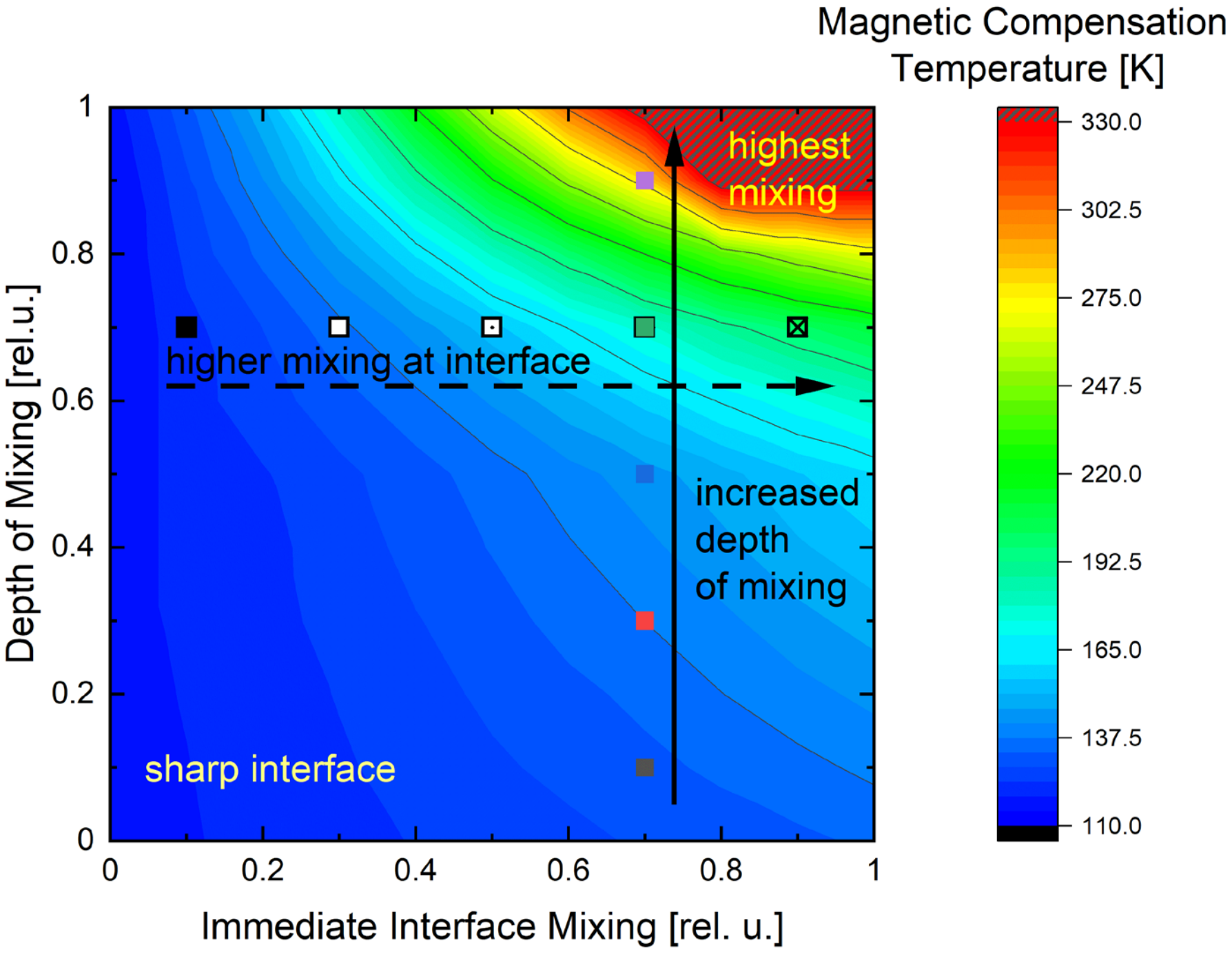

Fig. S7. Simulated compensation temperature as a function of the immediate interface mixing and the depth of mixing, from a sharp interface to a nearly fully mixed state.

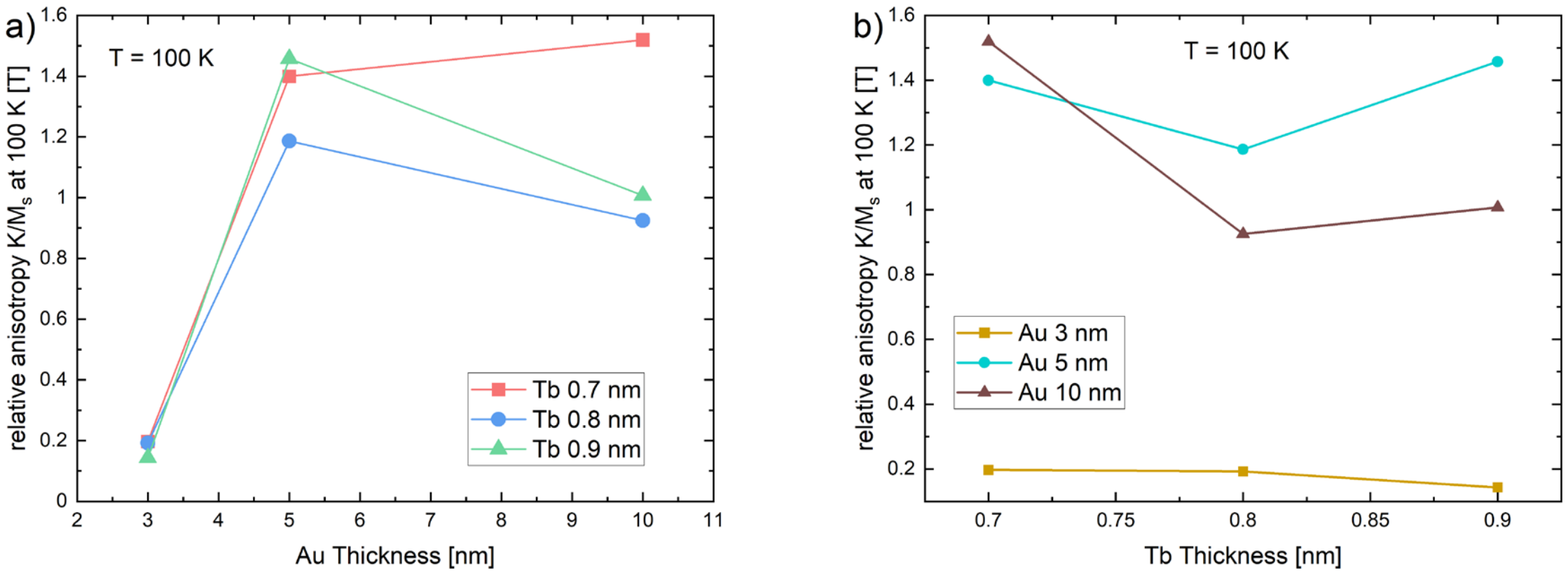

Fig. S8. Out-of-plane anisotropy proxy K/Ms obtained from the loops measured at T = 100 K for the samples with Au buffers of 3, 5 and 10 nm. a) Dependence on the Au thickness for each Tb thickness. b) The same data as a function of the Tb thickness for each Au thickness.

### ***Effective anisotropy***

As a measure of the effective anisotropy, we use the out-of-plane quantity K/Ms obtained from the loop analysis. Fig. S8 shows it at T = 100 K for the samples with Au buffers of 3, 5 and 10 nm. The anisotropy is lowest for the 3 nm buffers and considerably higher for the 5 and 10 nm buffers. However, $T_{Comp}$ of the samples with the 3 nm buffer lies between about 70 and 140 K, i.e., close to the temperature of the comparison, where the loops do not saturate within the available field and the proxy is not reliable. Because the samples are measured at different distances from their $T_{Comp}$, a quantitative comparison of the intrinsic anisotropy between samples is not possible from these data.